\PassOptionsToPackage{colorlinks=true, urlcolor=blue, citecolor=blue, linkcolor=blue}{hyperref}
\documentclass[sigconf, screen, nonacm]{acmart}
\acmConference[WWW '27 Companion]{Companion Proceedings of the ACM Web Conference 2027}{May 10--14, 2027}{Dublin, Ireland}
\acmYear{2027}
\acmDOI{}

\usepackage{enumitem}
\usepackage{booktabs}
\usepackage{graphicx}
\usepackage{xcolor}

\begin{document}

\title{\textbf{\emph{ECHO}}: Preserving, Unifying, and Exploring\\Humanity's Online History}
\author{Braden Switzer}
\email{switzerbraden79@data.syr.edu}
\affiliation{%
  \institution{Stony Brook University}
  \city{Stony Brook}
  \state{New York}
  \country{USA}
}

\author{Reza Zafarani}
\email{reza@data.syr.edu}
\affiliation{%
  \department{Data Lab, EECS Department}
  \institution{Syracuse University}
  \city{}
  \state{}
  \country{}
}

\begin{abstract}
The growing inaccessibility of social media data driven by API paywalling, legal restrictions, and platform decomposition has created a critical gap in the reproducibility of social media research. To bridge this gap, we present \emph{ECHO} (Exploratory Compendium of Humanity Online), a freely accessible, multimodal repository of social media data comprising over 1,200 datasets spanning graph, text, image, and video modalities across 110 platforms and 53 languages. Unlike existing repositories that are limited to a single modality or require institutional authentication, \emph{ECHO} directly hosts the vast majority of its cataloged datasets in unified formats and provides precomputed per-dataset analytics including interactive graph visualizations, topic clusters, word clouds, readability scores, and semantic similarity rankings---all accessible instantly without any download. Each hosted set is published as a versioned, checksummed \emph{ECHO Data Package} (EDP) that can be queried using DuckDB or R, and every record is available through a static Web API. \emph{ECHO} also offers a full-text search interface, platform and topic tag filtering, and a related literature panel to support dataset discovery and reuse. \emph{ECHO} is publicly available at \url{https://echo.directory}.
\end{abstract}

\keywords{Repository; Social Media; Data Analytics; Multimodal; Network Graph; Computational Social Science; Data Discovery}
\maketitle
%With the rise of the internet as, in many aspects, a replacement of humanity's concept of community, the accessibility of data for social media research can directly influence the way we understand how we, as a species, interact with each other on the grand scale.

% Most of modern human interaction comes from the online ecosystem; In order to understand, preserve, and maintain these communities, researchers need to be able to continue to study these dynamics at scale, open resources must be preserved in order to access this data. 

\section{Introduction}
\label{sec:intro}
Reproducible social media studies are fundamentally limited to the accessibility of the data that they operate from. As this availability begins to recede as seen in data hydration paywalling~\cite{twitterapi} and increased legal protection taken against data distribution and reproducibility~\cite{metaapi}, our lens must shift from simply accessing data to ensuring that a comprehensive view of humanity's history on the internet remains transparent to the public. 

While there exist many repositories that recount certain aspects of this history, especially that of Stanford's \emph{SNAP} datasets~\cite{leskovec2014snap} and ICPSR's \emph{SOMAR}~\cite{somar2023}, these resources highlight a persistent trade-off in the field: access is often guarded, and when it is open, the data is typically limited to a single modality or topic. \emph{SNAP} hosts an invaluable collection of network graph datasets alongside its widely used analysis library, but restricts itself to exclusively that modality. Researchers who seek datasets containing text, image, or video related data must look elsewhere. \emph{SOMAR}, however, is a data repository that contains a vast selection of sets to browse from, yet it lacks a consistently free access throughout the contained sets, as the overwhelming majority are gated behind requests which need authentication. \emph{ECHO} (Exploratory Compendium of Humanity Online) seeks to break the precedent of incomplete data access by offering an unabridged view of as many freely distributable social media datasets as we can find on the internet, directly hosting and distributing the vast majority of cataloged sets to guard against link rot and source inaccessibility, along with robust analytic visualizations and extensive content metrics unique to each individual set. With our easy-to-use search and filtering system, one may browse through over 1,200 cataloged datasets, each given ranked list of semantically similar datasets and a pointer to the original publication and, where indexed, the most cited papers that reference it. 

At this time, \emph{ECHO} lives at \url{https://echo.directory}.

\noindent The contributions of this work are as follows:
\begin{enumerate}[label=(\arabic*)]
\item We construct a pipeline that is able to digest a wide range of data formats and modalities to produce our customized analytics through a single, reproducible process.
\item We precompute our entire repository's analytics via our HPC cluster. The analytics can be immediately accessed, without any download, to display such analytics using a strict, but adaptive metric schema and comprehensible visualizations.
\item We display a list of semantically related datasets, which allows the user to navigate to other recommended datasets without the need to explicitly search for them.
\item We provide a unified public repository for research regarding tasks like community or sentiment detection in a common location where the user can search, filter, compare, share and explore similar sets, complete with citations and direct download links that serve the majority of cataloged datasets to ensure persistent availability independent of upstream sources.
\end{enumerate}

The remainder of the article is organized as follows: We will review similar repositories in Section~\ref{sec:related}. We will detail our ingestion and analytics pipeline in Section~\ref{sec:pipeline}. Section~\ref{sec:viz} covers the displayed metrics, visualizations, search and filtering interface, semantic similarity embeddings, and related literature discovery. We will conclude in Section~\ref{sec:conclusion}, followed by our commitment to the ethical use of the data that we host in Section~\ref{sec:ethics}.

\section{Related Work}
\label{sec:related}
Existing resources for social media dataset discovery can be broadly grouped into three categories: (I) single-modality network repositories, (II) multimodal repositories with restricted access, and (III) general-purpose data hosting platforms. \emph{ECHO} distinguishes itself from all three by combining open access, multimodal coverage, and precomputed per-dataset analytics under a unified catalog.

\begin{table}[!h]
\caption{Comparison of social media dataset repositories.}
\label{tab:repo-comparison}
\resizebox{\columnwidth}{!}{%
\begin{tabular}{lccccc}
\toprule
\textbf{Feature} & \textbf{SNAP} & \textbf{NR}\textsuperscript{a} & \textbf{KONECT}\textsuperscript{b} & \textbf{SOMAR} & \textbf{ECHO} \\
\midrule
Datasets\textsuperscript{c}      & $\sim$110  & 6,659       & $\sim$1,500 & $\sim$72& 1,230 \\
Modalities          & graph      & graph      & graph       & multi      & multi \\
Free access         & \checkmark & \checkmark & \checkmark  & $\sim$    & \checkmark \\
In-browser analytics   & $\sim$ & \checkmark  & $\sim$  & \texttimes & \checkmark \\
Text data     & \texttimes & \texttimes & \texttimes  & \checkmark & \checkmark \\
Semantic similarity & \texttimes & \texttimes & \texttimes  & \texttimes & \checkmark \\
Citation metadata   & $\sim$    & $\sim$  & $\sim$     & $\sim$  & \checkmark \\
\midrule
\multicolumn{6}{l}{\checkmark\ = yes \quad \texttimes\ = no \quad $\sim$ = limited support} \\
\multicolumn{6}{l}{\textsuperscript{a}NR = \emph{Network Repository}~\cite{nr}.} \\
\multicolumn{6}{l}{\textsuperscript{b}KONECT has since been deactivated.} \\
\multicolumn{6}{l}{\textsuperscript{c}All counts were last recorded 12/07/2026.} \\
\bottomrule
\end{tabular}%
}
\end{table}

\textit{Single Modality Repositories.} Stanford's \textbf{SNAP}~\cite{leskovec2014snap} and \textbf{Network Repository}~\cite{nr} represent the gold standard in open network data availability, offering curated graph datasets and, in the case of Network Repository, interactive in-browser graph visualizations. However, both scopes are limited exclusively to graph-structured data. \emph{ECHO} shares their open-access ethos while extending coverage to text, image, and video modalities.

\textit{Multimodal Repositories with Limited Access.} KONECT~\cite{konect}, the Koblenz Network Collection, was perhaps the most comparable predecessor to \emph{ECHO}: a network repository with per-dataset statistics and visualizations hosted at the University of Koblenz-Landau that has since been deactivated, leaving a gap in the availability of curated, analytics-equipped network data. ICPSR's \emph{SOMAR}~\cite{somar2023} offers a growing archive of social media datasets; however, the majority of its entries require institutional authentication or a formal access request, limiting immediate usability for independent researchers. \emph{ECHO} addresses both gaps: it remains actively maintained and requires no authentication, with hosting withheld only for a small number (58 currently) of datasets whose license, platform terms, or privacy constraints prevent redistribution.

\textit{General-Purpose Data Platforms.} Various platforms such as Hugging Face~\cite{huggingface} and Zenodo~\cite{zenodo} provide valuable distribution infrastructure but offer no domain-specific analytics, no unified schema, and no tools for exploring relationships between datasets.

\section{The Pipeline}
\label{sec:pipeline}

\emph{ECHO} ingests each dataset individually to produce an \emph{ECHO Data Package} (EDP) and a graph, text, and individualized metadata analytics. The following sections will describe how our loader ingests each dataset  in Section~\ref{sec:ingestion}, and how the cluster computes each analytic in Section~\ref{sec:analytics-pipe}.

\subsection{Ingestion and Loader Architecture}
\label{sec:ingestion}
Each dataset is specified by a short YAML recipe, from which \emph{ECHO} builds the corresponding \emph{EDP}. A single generic loader then ingests any EDP; dataset-specific behavior is configured through layered analytics settings rather than code. The loader instantiates a central orchestrator that composes three independent statistical mixins: text, graph, and media/metadata. The orchestrator performs no statistical computation itself. It dispatches to the domain-specific methods of each selected mixin and merges their outputs into a single schema-conformant catalog record.

The loader selects whichever data loading methods are appropriate for each dataset: edge lists for graph adjacency files, flat text loading for NLP corpora, chunk ingestion for corpora too large to hold in memory, a Parquet edge store queried with DuckDB for graphs exceeding in-memory processing limits, and per-record loaders for precomputed scores or media metadata. The loader then calls a single export function with citation metadata (authors, title, year, DOI, BibTeX), access metadata (download URL, license, verified URL status), temporal bounds, and a validated tag list drawn from the canonical established list of platform and topic tags. 

There exist three pipeline tiers: \textit{analyzed}, \textit{aggregate} and \textit{limited}. \textit{Analyzed} tier loaders are fully ingested from disk, operate on complete sets and follow the entire described pipeline. \textit{Aggregate} loaders are those that represent some sort of cumulative statistic. Data is loaded from disk, but does not contain any text corpora or network graph data. \textit{Limited} tier sets have a lack of public facing data (access gated by owner, unhydrated, etc). These sets can either be added to a cumulative registry, or plainly registered using the corresponding loader format, in the case that it has some unique value. Some sets will have followed the pipeline, yet need request from the original owner in order to access.

\subsection{Analytics Pipeline}
\label{sec:analytics-pipe}
Each dataset's analytics are precomputed using our HPC cluster, and loaded into ECHO's SQLite database, from which static dataset pages are built. The main exports of each run are \textit{analytics.json}, \textit{graph.json}, and its keyed catalog entry JSON that holds its basic metadata. Precomputing all of the metrics and storing them in our database allows users to open a single prebuilt page and view analytics representing potentially gigabytes of raw data, and requires no additional compute on server nor client side. \emph{ECHO} supports four modality types: graph and text data, image and video metadata (including GIFs), and miscellaneous quantitative statistics supplied with the original dataset.

\textit{Graph analytics.} For datasets that fit within memory, graph metrics are computed using NetworkX~\cite{networkx}. Computed metrics include density, number of connected components, degree assortativity, reciprocity rate, bridge bottleneck count, and the top-10 most central nodes (by in-degree by default; betweenness is optional). Communities of the displayed subgraph are detected using the Louvain~\cite{louvain} method by default. A spatial layout is produced using the ForceAtlas2~\cite{forceatlas2} algorithm and exported as a node-edge JSON file consumed by the Sigma.js~\cite{sigmajs} frontend renderer. For datasets exceeding five million edges, the edges are kept in a Parquet edge store and metrics are computed with DuckDB and NetworKit. These metrics are exact, except bridge detection on graphs above 300 million edges, which is computed on a sampled subgraph and documented in a sampling notes field in the export.

\textit{Text analytics.} Topic modeling is performed using BERTopic~\cite{bertopic} with sentence-transformers embeddings from a model chosen by language (\texttt{BGE-small} for English, \texttt{multilingual-E5-small} otherwise). Prior to embedding, Latin-script documents are lemmatized and stopwords are removed using spaCy~\cite{spacy}. Readability is measured using the Flesch-Kincaid Grade Level and the Automated Readability Index to provide context into the linguistic complexity of the text corpus. Word cloud frequencies, top hashtags, and top emojis are extracted separately from the full corpus. All other text metrics are computed on a capped sample of 50,000 records for readability and 20,000 documents for topic modeling, with the exact sample size recorded in the export for transparency.

\textit{Media analytics.} For datasets containing image, video, or GIF metadata, \emph{ECHO} records counts by media type and computes a visual density ratio indicating the proportion of records containing multimedia attachments. For datasets with per-record video metadata, a tiered metrics block reports view counts, duration distributions, and engagement statistics where available. Image, video, and GIF files are not analyzed; where licensing permits, they are hosted among the dataset's original files. Otherwise, irregular content metrics are uniquely calculated per-loader using values of a set attribute like sentiment scores or aggregate classification counts.

Trusted contributors can manage ingestion and HPC runs through an authenticated web interface.

\section{Metrics and Visualizations}
\label{sec:viz}
\emph{ECHO} is designed to highlight the most significant information that a researcher might want to know about a dataset before any download takes place. We precompute and display this information for each dataset that applies along the following five dimensions: its basic metadata, like title, author, and record count (Section~\ref{sec:metadata}); network graph metrics (Section~\ref{sec:graph-metrics}); text metrics (Section~\ref{sec:text-metrics}); content metrics, such as per-record summaries (Section~\ref{sec:media-metrics}); and related datasets and literature (Section~\ref{sec:search}).

\subsection{Catalog Metadata}
\label{sec:metadata}
Every dataset in \emph{ECHO} is accompanied by a standardized information card derived from its catalog record. Each card lists the canonical title,
original authors, publication year, license, detected languages, record count, and collection date, along with a plain-language summary of the dataset's contents, structure, and suggested research applications. Each
card also shows the dataset's detected modalities, its original source URL with a link-check badge for provenance, and a pipeline-tier badge
indicating the completeness of its analytics. Citation metadata is provided in Bib\TeX, APA, MLA, RIS, and CSL-JSON formats for direct use in academic work. Where licensing permits, \emph{ECHO} directly hosts and distributes the dataset files, providing a persistent download source independent of the original repository's availability.

\subsection{Graph Analytics and Visualization}
\label{sec:graph-metrics}
\emph{ECHO} renders an interactive graph visualization for each graph-modality dataset using Sigma.js, allowing users to pan, zoom, and inspect nodes directly in-browser. Graphs of up to 1,000 nodes are shown in full. For larger graphs, a representative 1,000-node subgraph is displayed: by default, the subgraph is seeded from the highest in-degree nodes and the edges between them are preserved, capturing the most structurally central portion of the network; for reply and thread-based networks, the largest connected component is selected instead, preserving coherent conversation structures rather than individual hubs. Node positions and community membership, precomputed via ForceAtlas2 and Louvain respectively, are reflected in the layout and node coloring. The renderer adapts to three graph types based on edge attributes present in the data: signed networks, where edge color reflects positive or negative relationships; weighted networks, where edge weight is visually encoded using color and thickness; and standard directed or undirected graphs, with directedness noted in the viewer caption.

\begin{figure}[t]
\centering
\includegraphics[width=\columnwidth]{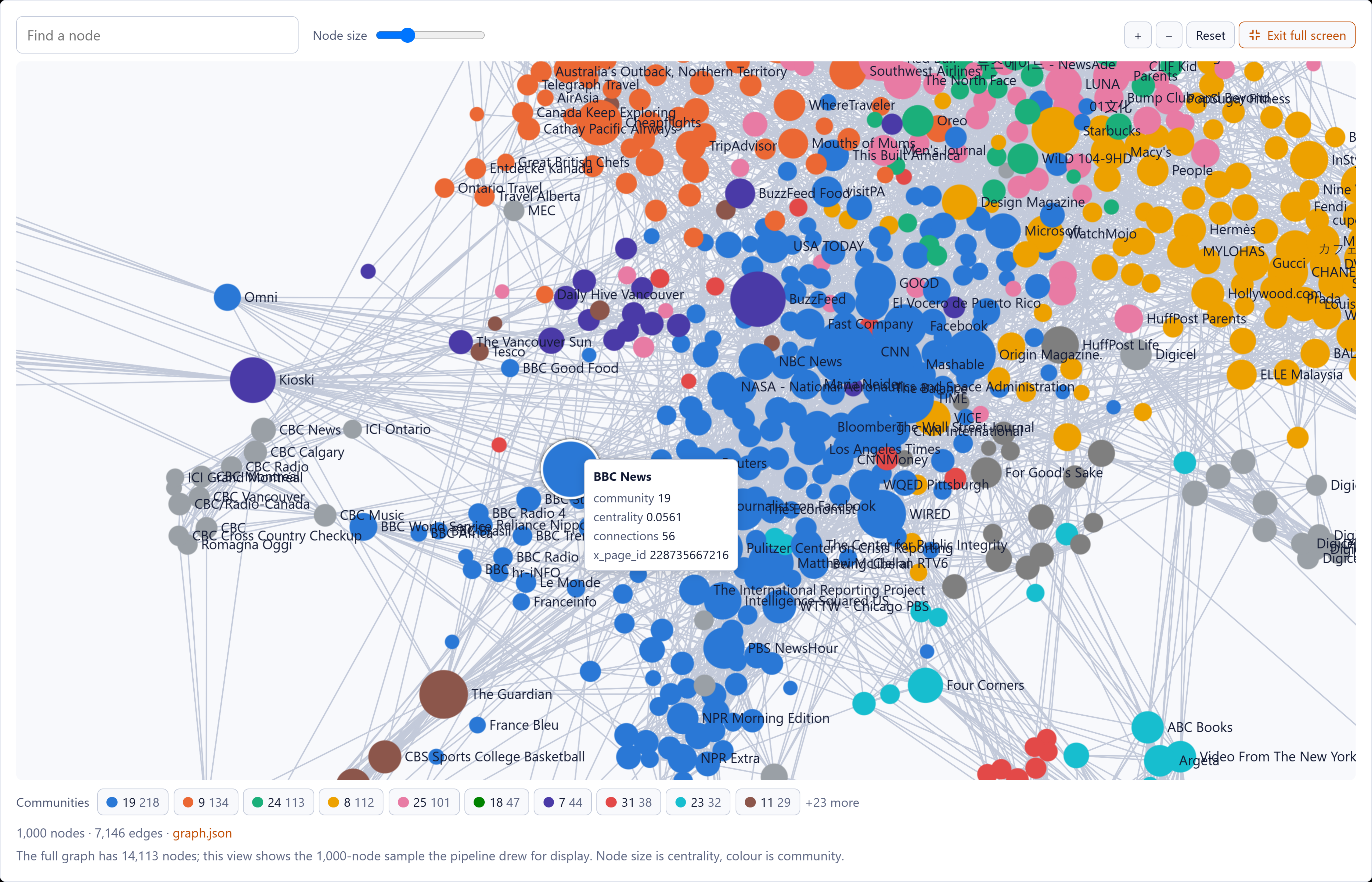}\vspace{-2mm}
\caption{Fullscreen view of the graph visualization panel for ``Facebook Pages — Company Category (Nov 2017)''~\cite{rozemberczki2019gemsec}.}
\label{fig:graph_viz}
\end{figure}

Beyond visualization, \emph{ECHO} displays the graph metrics described in Section~\ref{sec:analytics-pipe} for each dataset. For large graphs processed via the embedded database path, metrics that cannot be computed exactly are flagged as approximations alongside their sample size, preserving transparency about the precision of each reported value.

\subsection{Text Analytics and Visualization}
\label{sec:text-metrics}
\emph{ECHO}'s text analytics are designed to provide a meaningful summary of a corpus without requiring the user to download any data. Each text-modality dataset displays a word cloud of its 50 most frequent terms, sized by frequency, giving an immediate visual impression of the corpus's dominant themes. Topic clusters are displayed alongside their top weighted terms, surfacing common thematic structures across the corpus. Linguistic complexity is reported via Flesch-Kincaid Grade Level and the Automated Readability Index, providing context on the accessibility and sophistication of the original text. Top hashtags and top emojis are extracted and displayed when present. Each dataset page states whether its text metrics cover the full corpus and, if not, the sample sizes used for word counts, readability, and topic modeling.

\begin{figure}[ht]
\centering
\includegraphics[trim=0in 4in 0in 1.7in, clip, width=\columnwidth]{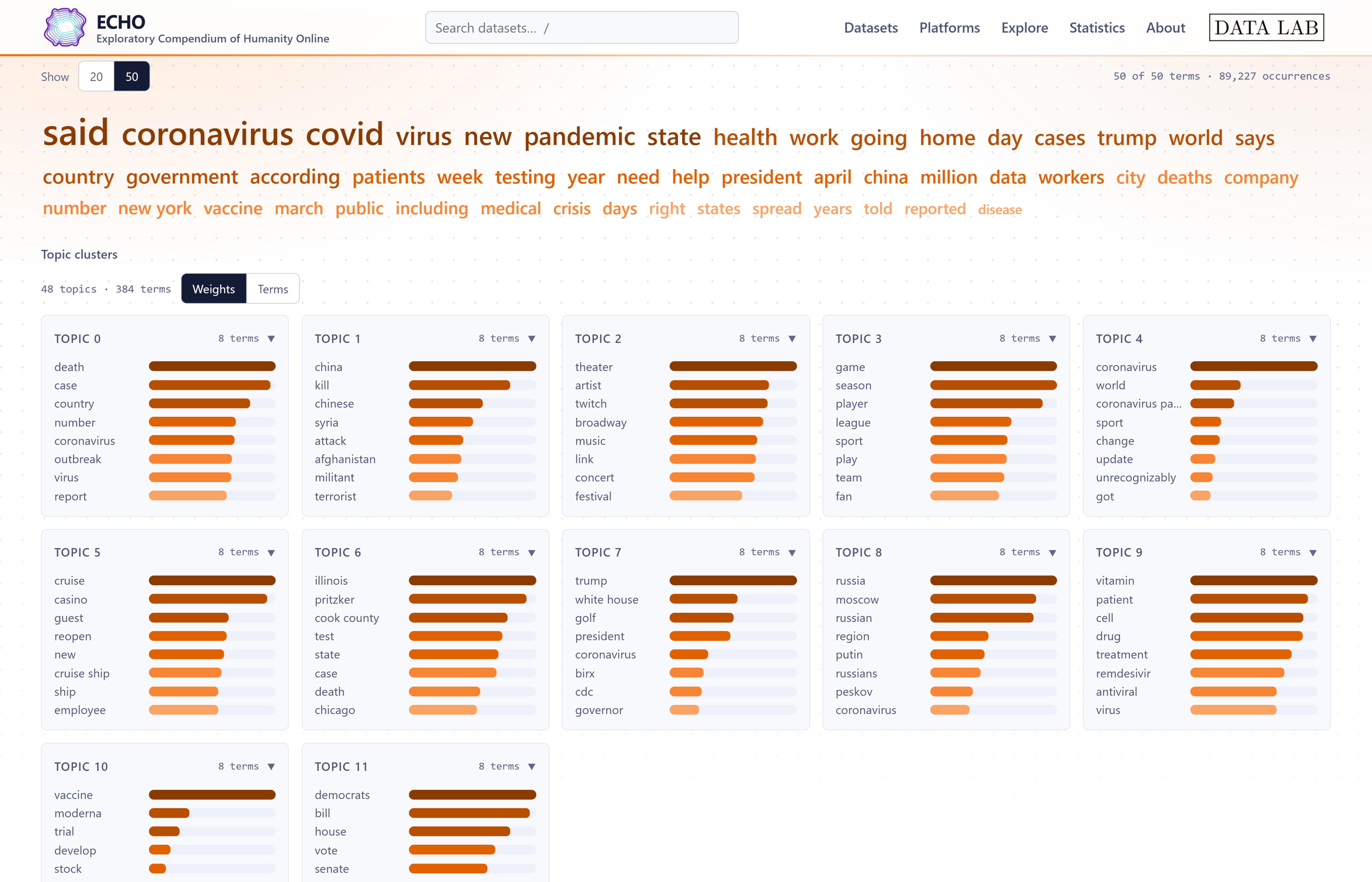}\vspace{-3mm}
\caption{Word cluster and word cloud visualizations for ``ReCOVery: COVID-19 News Credibility Repository''~\cite{zhou2020recovery}.}\vspace{-4mm}
\label{fig:text_viz}
\end{figure}

\subsection{Content and Media Metrics}
\label{sec:media-metrics}
For datasets that include image or video data, \emph{ECHO} displays counts by media type and a visual density ratio indicating the proportion of records that contain multimedia attachments. For datasets with per-record video metadata, an additional metrics block reports duration distributions, view counts, and engagement statistics where available. A third class of media metrics applies to datasets that ship with precomputed NLP scores attached to individual records --- for example, per-post sentiment, toxicity, or engagement values distributed alongside the raw data. In these cases, \emph{ECHO} aggregates the per-record scores into mean, minimum, maximum, standard deviation, and a low/medium/high distribution, displayed as interactive distribution cards. The rendering layer for this block is fully generic: any dataset providing numeric per-record fields is displayed automatically without any frontend changes required.

\subsection{Search, Discovery, and Related Literature}
\label{sec:search}
\emph{ECHO} provides a weighted full-text search interface over all its catalog entries, indexing each entry's title, summary, tags, authors, platforms, and topics with field-specific weights that prioritize title matches above all others. Results are further filterable by platform tag, topic tag, modality, pipeline tier, language, publication year range, and collection decade. Each dataset page additionally surfaces a ranked list of semantically similar datasets, computed offline using cosine similarity over \texttt{Qwen3-Embedding-4B} embeddings of each entry's title, summary, tags, source-paper title, most frequent words, and topic terms. The 10 most similar datasets per entry are precomputed and shown, requiring no runtime inference. Finally, entries whose source paper is indexed by Semantic Scholar surface related academic literature via the Semantic Scholar API~\cite{semanticscholar}, presenting the most commonly cited papers that reference the original dataset publication directly within the catalog page.

\section{Conclusion}
\label{sec:conclusion}
\emph{ECHO} is a large-scale social media data repository with a focus on interactive analytics to contextualize its 1,200+ freely accessible cataloged datasets. While sources of such data exist scattered across the internet, only \emph{ECHO} combines direct dataset hosting, multimodal coverage across graph, text, image, and video data, and precomputed per-dataset analytics visualizations under a single open-access catalog. The platform is designed to combine the scale and accessibility of general-purpose repositories with the domain-specific analytics depth of specialized tools without requiring any download or authentication. Future work includes a public Python package enabling researchers to programmatically query, filter, and sample hosted datasets, wrapping ECHO's Web API and in-place Parquet access with the intention of bringing \emph{ECHO}'s catalog into standard research workflows.

\section{Ethical Use of Data and Informed Consent}
\label{sec:ethics}
\emph{ECHO} indexes only datasets that their creators have already made public, and each keeps its original authors and license. Packages are checked for e-mail addresses, phone numbers, IP addresses, and user handles; packages with findings are held for manual review and are either published, with such fields masked where needed, or rejected. Where a platform's terms forbid redistributing content, only identifiers (e.g., tweet IDs) are listed and the page is marked accordingly. Dataset authors may request removal at any time by writing to us. Users remain responsible for obtaining ethical approval for their own research.

\bibliographystyle{ACM-Reference-Format}
\bibliography{references}
\end{document}